\documentclass[prb,amsmath,amssymb,floatfix,a4paper, twocolumn]{revtex4-2}    %,

\usepackage[unicode=true, colorlinks=true, citecolor={blue!80!black}, urlcolor={blue!50!black}, linkcolor = {blue!80!black}]{hyperref}
\usepackage{rotating}

\usepackage{color}
\usepackage{comment}
\usepackage{float}
\usepackage{dsfont}

\usepackage{bbm}

\usepackage{xcolor}
\usepackage{cleveref}
\usepackage[normalem]{ulem}

\usepackage[percent]{overpic}

\definecolor{darkred}{RGB}{139,0,0}
\definecolor{darkviolet}{RGB}{148,0,211}
\definecolor{peru}{RGB}{205,133,63}
 
\usepackage{amsmath}

\newcommand{\ket}[1]{\left| #1 \right. \rangle}

\begin{document}
\title{Multigap superconductivity and direct Rashba in proximitized Ge}
\author{Florinda {Vi\~nas Bostr\"om}}
\affiliation{Niels Bohr Institute, University of Copenhagen, DK-2100 Copenhagen, Denmark}
\author{Karsten Flensberg}
\affiliation{Niels Bohr Institute, University of Copenhagen, DK-2100 Copenhagen, Denmark}

\begin{abstract}
Germanium based super-semi structures for quantum computation has gained attention for its silicon and CMOS compatibility, its large hole mobilities, and the ability to  induce a hard superconducting gap. In contrast to many other semiconductor compounds, much the relevant physics in low-dimensional germanium is governed by heavy and light holes, and their interaction. The heavy and light holes will obtain different effective pairings, as well as off-diagonal pairing terms in the hole band basis in proximity to a superconductor. Such a  non-trivial pairing matrix can induce multigap structures, which in addition is affected by the effective spin-orbit coupling, as well as possible strain. Here we model a quasi-one and two-dimensional junction between normal and proximitized germanium using the Luttinger-Kohn and a BdG Hamiltonian, and take the effective spin-orbit coupling into account via so-called direct Rashba, so that the resulting spin-orbit coupling is a direct consequence of the confinement and an applied electric field.  We show that conductance measurements of the normal-superconducting junctions can be used to probe the non-trivial superconducting gap structures.

\end{abstract}

\maketitle

\section{Introduction}
\begin{figure}[t]
    \centering
\includegraphics[width=1\linewidth]{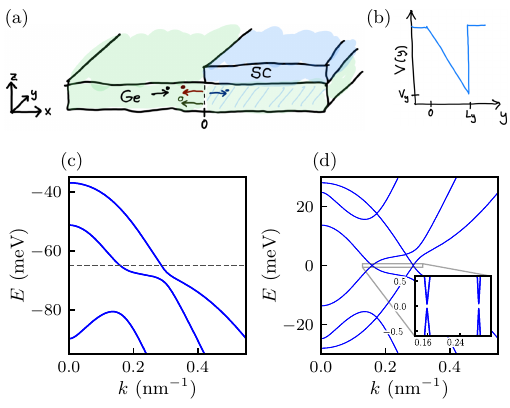}
    \caption{(a) Sketch of system, directions and confinement: confinement in $y$ and $z$, $E(y)$-field. (b) Schematic drawing of the quantum well defined by confinement and applied voltage. (c) Bulk bands for quasi-one dimensional confined N and (d) proximitized Ge with chemical potential $\mu_S = -65$~meV as marked with dashed line in (c). Here $L_y = L_z = 10$~nm.}
    \label{fig:setup}
\end{figure}
Quantum devices based on two-dimensional hole gases (2DHGs) in germanium has been suggested as a feasible platform for quantum computation; it can host both spin-based qubit types and can be proximitized to host an effective superconductive gap. Together with CMOS compatibility this makes the germanium 2DHGs,  an ideal candidate for future hybrid quantum architectures.\cite{Kiyooka2026, Vivrekar2026, Sokolova2026, Shah2026, Tacchini2026, Fabris2026, Lakic2025, Laubscher2024,Valentini2024, Sagi2024, Tosato2023, Scappucci2020, Aggarwal2021, Hendrickx2021, Sammak2019, Hendrickx2019} One important application of low-dimensional germanium is for use in Andreev spin qubits, where spin physics, spin orbit coupling, band engineering as well as superconductive pairing are all important features, and where the mixing of light - and heavy hole bands could contribute to the needed velocity imbalance.\cite{Padurariu2010,Chtchelkatchev2003,Park2017,Adelsberger2023,Hoffman2025,Plautz2026} 
While the pairing mechanism for proximitized germanium is not fully know, it is clear that the hole band structure with interacting light holes (LHs) and heavy holes (HHs) causes non-trivial superconducting pairing, with different pairings for the hole types, as well as both band- and spin mixing pairing terms. \cite{Babkin2024, Pino2025, Babkin2026}

In this work, we describe a quasi-two dimensional hole gas and a quasi-one-dimensional Ge rectangular wire, which can be formed by a narrow channel in the hole gas, with direct Rashba  spin-orbit coupling (SOC)\cite{Kloeffel2011,Kloeffel2018,Winkler2003} from confinement and an applied in-plane electric field. This approach includes the effective Rashba splitting to all orders, and captures the fact that the HH and LH bands are split differently. By proximitizing a region of the system, with a non-diagonal paring matrix in the HH/LH basis, we study the effect of the non-trivial gap structure and SOC in a normal-superconducting (NS) junction calculating scattering parameters and conductance. We find that for the case of an off-diagonal paring matrix (and/or spin-orbit splitting together with substantially different LH/HH diagonal pairing elements), the proximitized region has a multigap structure,  which we suggest could be seen in conductance measurements. In previous studies strain in germanium devices has been shown to reduce spin splitting in Andreev spin qubits\cite{Coppini2026}. Here, we nuance the discussion by comparing the strain effect on devices with different confinement and effective SOC. By using a gate defined in-plane electric field perpendicular to growth direction, we show that the reduced spin-splitting can be overcome. 
Our main findings show that the structured pairing matrix can give rise to a non-trivial multigap structure of the proximitized germanium, which could be seen in conductance measurements of a germanium NS junction.

The remainder of the paper is organized as follows: 
In section~\ref{seq:model} we present the model Hamiltonian for the germanium sample with a normal and a superconductive proximitized part, and the methods used for the calculations. In section~\ref{seq:res} we present the results: in \ref{sec:resN} we start with a discussion of confinement and discuss the effects of confinement, strain, and electric field on the normal germanium structures, then in \ref{sec:resS} we present the non-trivial gap structure in the proximitized superconducting sample region, and present the calculated conductance based on the NS setup. Section~\ref{seq:conclusion} contains concluding remarks.

\section{Model}\label{seq:model}
We consider an NS junction, where the two regions consist of normal and superconducting germanium. The superconducting region is proximitized equally everywhere, with a proximitizing metal grown on top of the semiconductor in mind.\cite{Aggarwal2021, Valentini2024, Sagi2024, Fabris2026} The BdG Hamiltonian on each side of the junction is described by $\mathcal{H} = \frac{1}{2}\psi^{\dagger}H\psi$,
with
\begin{equation}
    H = \begin{pmatrix}
        H_{N} & H_S \\
        H_S^{\dagger} & -\mathcal{T}H_{N}\mathcal{T}^{-1}
    \end{pmatrix},
    \label{eq_ham}
\end{equation}
with the time reversal operator $\mathcal{T}$. 
The Hamiltonian for the normal side ($x<0$ in Fig.~\ref{fig:setup}(a)) is given by
\begin{equation}
    H_N = H_{LK} + H_{BP} -e \mathbf{E}\cdot  \mathbf{r}.
\end{equation}
\begin{figure*}[t]
    \centering
\includegraphics[width=1\linewidth,]{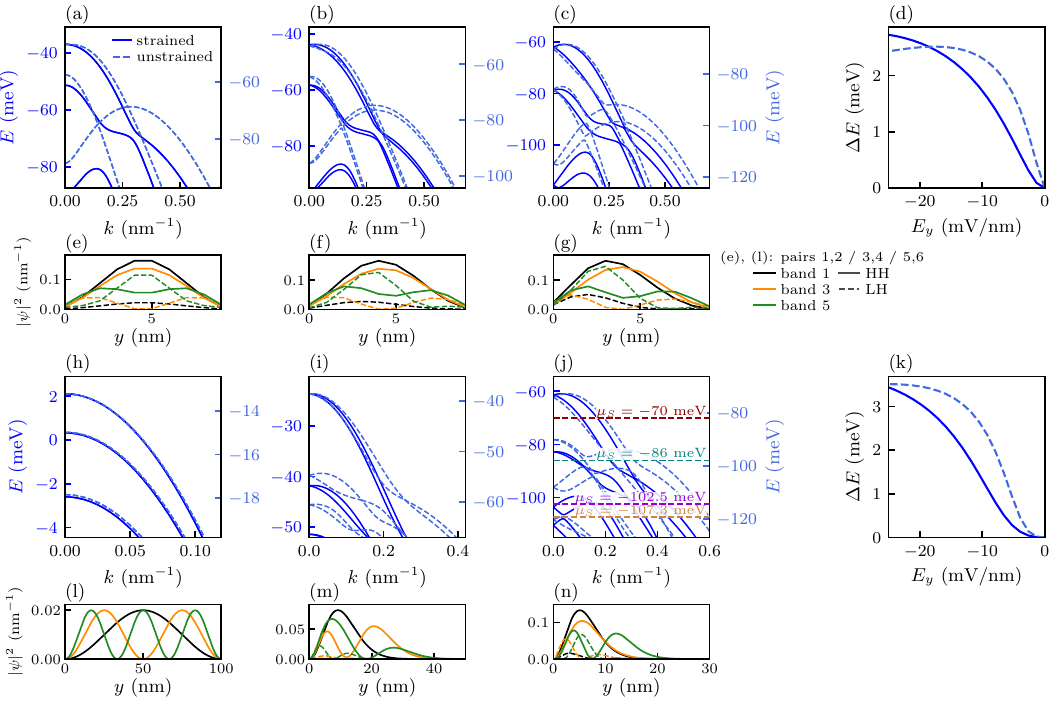}
    \caption{(a) -- (c): Bulk bands for a confined case, $L_y = L_z = 10$~nm, with (a) no electric field applied, (b) $E_y = -1.56$~mV/nm (c) $E_y = -6.25$~mV/nm.  The bands for the unstrained case have been adjusted with a constant energy shift so that the topmost band edge align with the strained case. The bands in the (b) -- (c) plot are degenerate only at $k= 0$, while in (a)  they are degenerate for all $k$. (d) Direct Rashba band splitting $\Delta E$ as a function of applied voltage.  (e) -- (g) Probability densities for the corresponding wave functions in the $y$-direction, taken for $k$ at the topmost bands maximum. Bands indices are counted from the top of the band structures. In (e) an average between the doubly degenerate bands is taken. (h) -- (k) Shows corresponding plots for a $L_y \times L_z = 100$~nm~$\times 10$~nm. In (j) the different chemical potentials $\mu_S$ are shown, that are used in Figs.~\ref{fig:SC_mu} and \ref{fig:muN_sweep}. The chemical potentials are chosen to cross one, two and three pairs of bands and in addition, one value is chosen to cross the same band multiple times. (l) -- (n) Probability densities for the corresponding wave functions in the $y$-direction. }
    \label{fig:bulkbands}
\end{figure*}
 We assume that the chemical potential $\mu$ lies in the HH and/or the LH bands, while conduction and split-off bands are neglected. Hence, we can describe the semi-conductor with the Luttinger-Kohn Hamiltonian\cite{Willatzen2009}
%\begin{widetext}
    \begin{equation}
    \begin{split}
         &H_{LK} = -\mu \\
         &+\frac{\hbar^2}{2m_h}\begin{pmatrix}
         \gamma_1 k^2 + A & 0 &B & C \\
         0 & \gamma_1 k^2 + A  & C^* & -B^* \\
         B^* & C & \gamma_1 k^2 - A & 0 \\
         C^* & -B & 0 & \gamma_1 k^2 - A 
     \end{pmatrix} 
    \end{split}    
 \end{equation}
%\end{widetext}
written in the angular momentum basis 
\begin{equation}
    \ket{J, m_J} = \{\ket{3/2, 3/2}, \ket{3/2, -3/2}, \ket{3/2, 1/2},\ket{3/2, -1/2} \} 
\end{equation}
where $m_J = \pm 3/2\  (1/2)$ corresponds to the HH (LH) band.
Here  $m_h = -m_0$ is the bare hole mass, and
 \begin{equation}
     \begin{split}
         A &= \gamma_2 (k_x^2 + k_y^2 -2 k_z^2) \\
         B &= -2\sqrt{3} \gamma_2 (k_x -i k_y)k_z \\
         C &= -\sqrt{3} \gamma_2 (k_x^2 -k_y^2)+ 2i \sqrt{3} \gamma_3k_xk_y
     \end{split}
 \end{equation}
with Luttinger parameters $\gamma_1 =13.4$ and $\gamma_2 = \gamma_3 \equiv \gamma_s  = 5$.\footnote{We use the common approximation  $\gamma_2 = \gamma_3$ here, standard for Ge.\cite{Winkler2003}}
In this basis, the time reversal operator is given by $    \mathcal{T} = -s_y\otimes\sigma_z K$, were the Pauli matrices $\sigma$ ($s$) accounts for the LH/HH (pseudo-spin/Kramers) subspace. 
On the normal side of the junction ($x\leq0$) $H_S = 0$, and on the proximitized side ($x>0$) the superconducting pairing between the hole and anti-hole blocks are given by\cite{Babkin2024}
\begin{equation}
    H_S = \begin{pmatrix}
        \Delta_H & 0 & \Delta_{HL,a} &   \Delta_{HL,b}  \\
        0 & \Delta_H & \Delta_{HL,b}^* & -\Delta_{HL,a}^* \\
        \Delta_{HL,a}^* & \Delta_{HL,b} &\Delta_L & 0 \\
        \Delta_{HL,b}^* & -\Delta_{HL,a}  & 0 & \Delta_L
    \end{pmatrix}
\end{equation}
The different pairing terms account for intraband HH ($\Delta_H$), LH ($\Delta_L$) pairing, and interband same- ($\Delta_{HL,a}$) and opposite-pseudo spin ($\Delta_{HL,b}$) pairing and are defined in terms of the parent gap $\Delta_0$ as\cite{Babkin2024}
\begin{equation}
   \begin{split}
        \Delta_H &=  -t_+t_- \Delta_0 \\
    \Delta_L &=  - (t_+t_- + 2t_z^2)\frac{\Delta_0}{3} \\
 \Delta_{HL,a} &= \sqrt{\frac{2}{3}} t_-t_z\Delta_0  \\
\Delta_{HL,b} &=  t_-^2 \frac{\Delta_0}{\sqrt{3}} \\
   \end{split}
\end{equation}
with $t_{\pm} = \frac{1}{\sqrt{2}}(t_x \pm it_y)$. Here $t_x,t_y,t_z$  are the tunneling amplitudes between the germanium $p$-orbitals and the superconductor $s$-band \cite{Babkin2024}. 
We use parameters corresponding to incoming holes to the proximitizing superconductor with direction $\mathbf{t} = (t_x,t_y,t_z) \propto (1,1,2)$, and subject to a parent gap $|\Delta_0| \sim  0.2$~meV, with an induced Al gap in mind. The $\mathbf{t}$ direction is not crucial for the physics presented here, as long as the special angles where $t_x = t_y = 0$ or $t_z = 0$ are avoided.

\subsection{Strain}
To see the effects of strain we include it at the level of constant strain on all sites in our model,  using the Bir-Pikus Hamiltonian\cite{Willatzen2009,Abadillo-Uriel2023, Valvo2025}

\begin{widetext}
\begin{equation}
    H_{BP} = \begin{pmatrix}
         -a_v\epsilon_A -\frac{1}{2}b_v\epsilon_D & 0  &d_v(\epsilon_{xz}-i\epsilon_{yz}) & -id_v\epsilon_{xy} \\
         0 &  -a_v\epsilon_A -\frac{1}{2}b_v\epsilon_D & id_v\epsilon_{xy} & -d_v(\epsilon_{xz}+i\epsilon_{yz}) \\
         d_v(\epsilon_{xz}+i\epsilon_{yz}) & -id_v\epsilon_{xy} & -a_v\epsilon_A +\frac{1}{2}b_v\epsilon_D & 0 \\
          id_v\epsilon_{xy}& -d_v(\epsilon_{xz}-i\epsilon_{yz}) & 0 & -a_v\epsilon_A +\frac{1}{2}b_v\epsilon_D 
     \end{pmatrix} 
\end{equation}
\end{widetext}
where $\epsilon_A = 2\epsilon_{xx}+\epsilon_{zz}$ and $\epsilon_D = 2\epsilon_{xx}-2\epsilon_{zz}$, and with material dependent deformation potentials $a_v,b_v,d_v$ . %The term $a\epsilon_A$ gives a constant energy shift so this can be neglected. 
With a typical germanium 2DHG grown on a SiGe substrate, we consider compressive strain in the out-of-plane $z$ direction, and tensile strain in the in-plane $x$ and $y$ directions, and have assumed long range strain fluctuations from a substrate, see Appendix~\ref{app:strain} for details and parameters. In the results all strain components and deformation potentials are approximated as constant in the sample.

\begin{figure}[h] 
\centering 
\includegraphics[width=1\linewidth]{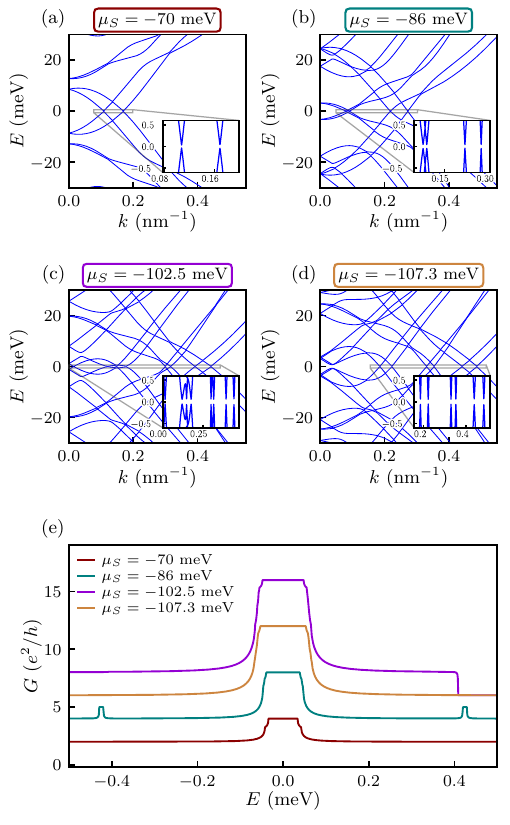}
\caption{(a) -- (d) Bulk bands for the superconducting Ge with cross section $L_y \times L_z = 100$~nm~   $\times \ 10$~nm and $E_y = -6.25$~mV/nm, for varying $\mu_S = -70, -86, -102.5, -107.3$~meV, with zoom-in on the resulting gaps. (e) Corresponding conductance for the case $\mu_N = \mu_S$. } 
\label{fig:SC_mu} 
\end{figure}

\subsection{Device modeling}
To include the effect of confinement we use the envelope function approximation $k_i \rightarrow -i\partial_i$,\cite{Winkler2003,Willatzen2009} for $i = x, y, z$ and put the Hamiltonian on a tight binding lattice and solve for scattering states using the KWANT package\cite{Groth2014}. When the system is confined and an applied electric field is taken into account, structural inversion symmetry is broken, and the effective bands split. We calculate this direct Rashba it coupling\cite{Kloeffel2011,Kloeffel2018,Winkler2003} from confinement in two directions $y$ and $z$, where $z$ is the growth direction of the 2DHG and an applied electrical field $E = E_y y$ (or  $E = E_z z$), cf.~Fig~\ref{fig:setup}.  The direct Rashba is quantified by the splitting of the two topmost bands $\Delta E = \max(E_0(k))-E_0(k=0)$, where $E_0$ is the normal valence band highest in energy, see Fig.~\ref{fig:bulkbands}.

To calculate conduction of the  NS junction we use a generalized BTK formalism\cite{Blonder1982} for the full band model, for a case of a 2DHG and for a quasi-one dimensional device that could be realized as an etched channel in the 2DHG. In both case both width $y$ and thickness $z$ are fully treated as confinement directions, all relevant subbands into account. 
We use KWANT together with a projection onto a reduced basis set for the transport calculations, see Appendix~\ref{app:mode} for details. Due to the mixed nature of the effective hole bands, interband (Andreev) scattering is a likely process at the NS interface. This is taken into account without any further assumptions in the calculations.
To mimic a $\delta$-like potential barrier we employ a one-site-wide constant barrier at the NS interface ($x= 0$) with strength $Z$.

\section{Results}\label{seq:res}
\subsection{Confinement, strain, and direct Rashba in normal Ge}\label{sec:resN}
Figure \ref{fig:bulkbands} shows bulk bands for a normal germanium quasi-one dimensional channel with $L_y = L_z = 10$~nm, and for a 2DHG with $L_y = 100$~nm and $L_z = 10$~nm, with and without applied in-plane electric field, described by $H_N$. In addition, corresponding wave functions as well as corresponding effective spin-orbit splitting (highest splitting in $k$ between the two topmost energy subbands) as a function of electric field strength is shown.
For an applied field in the $y$ direction, the induced Rashba splitting is substantial, and band mixing becomes large  with increasing field, but less so for the strained case. For a 2DHG with an applied field in the out-of-plane $z$ direction, bands never become substantially mixed for the field strengths we use, see Appendix~\ref{app:Ez}. 

For different confinement dimensions $L_y \times L_z $ of the system, the band structures show qualitatively different behavior. For a thin wire structure ($10 \times 10$~nm, Fig.~\ref{fig:bulkbands}(a) -- (c)), confinement and strain both have large effect on the band structures. The wave functions (Fig.~\ref{fig:bulkbands}(e) -- (g)) are similar to particle in a box states, even for a strong electric fields. In addition, the HH and LH states are strongly mixed. In contrast, Fig.~\ref{fig:bulkbands}(h) -- (j) shows that for a 2DHG, strain dominates over confinement as long as the in-plane electric field is small, so that band mixing is small.  
The electric field has to be large to compete with strain, but at larger fields both confinement and field induced band mixing is present. Since the electric field is perpendicular to the well,  the holes are pushed into a small region and effectively confined in the $y$-direction, which can be seen in the wavefunctions in Fig.~\ref{fig:bulkbands}(l) -- (n). This confinement favors quantization along the $y$ axis,  competing with the strain-induced quantization along $z$. As a result, HH--LH mixing becomes stronger with increasing field, while the induced direct Rashba is comparable to that of the quasi-one dimensional case.

\subsection{Proximitized Ge and NS transport}\label{sec:resS}
Figure~\ref{fig:SC_mu} shows quasi-one dimensional bulk band structure for proximitized germanium and corresponding conductance from an NS setup with cross section $L_y \times L_z = 100 \times 10$~nm with an applied in-plane electric field $E_y = -6.25$~mV/nm.  The chemical potential $\mu_S = \mu_N$ is chosen so that it crosses one, two or more spin-split bands, corresponding to the dashed lines in Fig~\ref{fig:bulkbands}(j). To be able to obtain a multigap structure, where more than one gap magnitude is present, $\mu_S$ has to cross more than two different (spin-split) bands, since two bands are time reversal partners will see the same effective superconducting pairing magnitude. 
Such multigap structure is present for $\mu_S = -86$~meV in Fig.~\ref{fig:SC_mu}(b) at $E \approx \pm 0.43$~meV, and can be seen as peaks in the conductance in Fig.~\ref{fig:SC_mu}(e). Theses satellite peaks are caused by Andreev reflection for a single channel, as a minigap is opened above the main superconducting gap. An additional type of multigap feature is seen in Fig.~\ref{fig:SC_mu}(c), where band maxima (minima) are present above (below) the effective induced gap at $E \approx \pm 0.40$~meV. In contrast, this feature originates from a normal anti-crossing, independent of  the details of the pairing matrix, and can be seen as a step in the corresponding conductance, in this case only for $E>0$. 

\begin{figure}
    \centering
\includegraphics[]{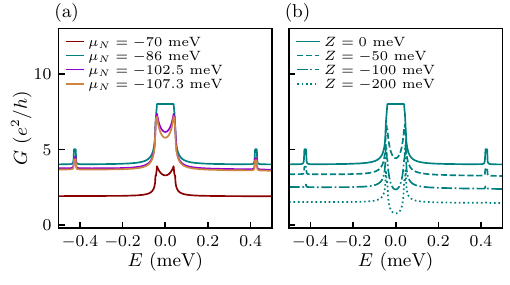}     
    \caption{(a) Conductance for $\mu_N = -70, -86, -102.5, -107.3$~meV while keeping $\mu_S = -86$~meV. All other parameters as in Fig.~\ref{fig:SC_mu}.  (b) Conductance for barrier strength $Z = 0, -50, -100, -200 $~meV corresponding to bands in Fig.~\ref{fig:SC_mu} (b), $\mu = \mu_S = -86$~meV.  }
    \label{fig:muN_sweep}
\end{figure}

In Fig.~\ref{fig:muN_sweep} we vary $\mu_N$ so that there is a chemical potential mismatch at the NS interface, keeping $\mu_S = -86$~meV fix, so that a different number of normal hole bands lies within the superconducting gap. We see that the satellite peaks is visible in the conductance for the cases shown, except for when $\mu_N$ is placed too shallow. However, to avoid normal reflection and favor Andreev scattering, a rather  shallow $\mu_N$ value is preferable. To see a multigap structure in conductance measurements we need to be at least in the two-band regime, so that the chemical potential crosses two band pairs in the superconducting region. Ideal is to have two bands crossing the chemical potential, since the multigap conductance peaks shrinks with increasing $\mu_N$ depth.
 Figure~\ref{fig:muN_sweep}(b) shows conductance for increasing barrier height. When introducing a barrier we see, 
 as expected, that the effect of a potential barrier is qualitatively similar to that of a chemical potential mismatch. With an effective potential barrier, the satellite peaks are affected in a similar way as the main superconducting gap plateau around $E=0$: the incoming mode cannot enter the superconducting region, since no state is present at the energy of the incoming particle, so it must be reflected as a particle or an anti-particle. Without a barrier, all scattering is of Andreev type, but when introducing a barrier normal reflection is allowed, and increases with increasing barrier height, which makes the peaks less profound.

The origin of the multigap structure is that the effective bands see different pairing amplitudes. To get a nontrivial structure in the effective pairing, it is sufficient to have an off-diagonal pairing matrix in the effective eigenbasis for the affected bands. This means that a pairing matrix with $\Delta_H = \Delta_L$ and no off-diagonal elements (i.e., a pairing matrix dependent on only one parameter, $\Delta_0$) is not sufficient to induce non-trivial pairing. In theory, the minimal condition is to have \emph{either} $\Delta_H \neq \Delta_L$ together with substantial effective SOC. However, in practice, spin-orbit splitting is often the smallest energy scale, and to see a non-trivial gap structure of substantial size, off-diagonal elements of the pairing matrix (written in the band basis) is needed. One way to see that the off-diagonal elements of the pairing matrix is essential to the structure in a similar way to the SOC is that they mix states that are non-interacting in absence of SOC. In conclusion, there are different underlying mechanisms that can cause a non-trivial multi-gap structure resulting in satellite peaks. The necessary and and sufficient conditions are listed in Table\ref{tab:multigaps}.

\begin{table}
    \centering
    \vspace{1cm} 
     \begin{tabular}{c||c|c| c}
     &$H_S \propto \mathbbm{1} $& $H_S$ diagonal & $\Delta_{HL,a (b)} \neq 0$ \\
     \hline \hline
         No SOC &  No & No &  Yes \\
         \hline
         SOC  & No & Yes  &Yes
     \end{tabular}
    \caption{ Tabular of the possibility to see a non-trivial multigap structure in proximitized Ge, for different structures of the pairing matrix $H_S$ and presence of substantial spin-orbit splitting.}
    \label{tab:multigaps}
\end{table}

\section{Conclusion} \label{seq:conclusion}
We have studied the band structure and induced superconductivity in germanium hole in quasi- one and a two-dimensional structures, using a Luttinger–Kohn model with strain and direct Rashba. 
Confinement has a strong effect on HH--LH mixing, leading to that the direct Rashba spin–orbit coupling acts differently on each confined band, and the resulting spin splitting varies with momentum and differs between bands.
In quasi-2D structures strain competes with confinement but a strong in-plane electric field can give a large effective Rashba splitting. The electric field pushes the holes into a narrow triangular well at the edge of the sample, so the system effectively becomes one-dimensional. The in-plane field therefore allows tuning of both the strength of the spin–orbit coupling and the effective dimensions.
In proximitized germanium the qualitative behavior is largely determined by the chemical potential, but can for suitable values exhibit effective multigap structures originating from a nontrivial pairing matrix. Such nontrivial multigap structure can be seen in the NS conductance as satellite features above the smallest proximity induced gap, which could be used to probe the pairing matrix structure for germanium 2DHGs.

 \section{Acknowledgments}
We thank Jeroen Danon and Antonio Manesco. 
FVB acknowledges funding from the European Union’s Horizon Europe research and innovation programme under the Marie Sk\l{}odowska-Curie grant agreement No 101204715 and KF from the European Research Council (Grant Agreement No. 856526). 

\emph{AI usage statement: } We used Claude (Opus 5.5) to adjust code and perform some of the calculations, as well as for writing scripts to produce figures from data.

\bibliography{Gelib.bib}

\appendix
\section{Conductance calculation in transverse mode space}
\label{app:mode}
To calculate the conductance using Kwant, we need to solve a dense generalized eigenvalue problem of size $8N_\perp \times 8N_\perp  = 8N_yN_z \times 8N_yN_z$ for our tight binding Hamiltonian. This becomes too large to be feasible for the case of $L_y = 100$~nm. To overcome this, we project the problem onto a reduced transverse basis. Let
\begin{equation}
A(k)=h_0+T_0e^{ika}+T_0^\dagger e^{-ika}
\end{equation}
be the particle block of the normal-state Bloch Hamiltonian, measured from the chemical potential, with $h_0$ the on-site Hamiltonian corresponding to $H_N$, and $T_0$ the particle block of the hopping matrix $T$. At each of $N_k$ equally spaced momenta $k\in[-k_{\max},k_{\max}]$ we compute the $n_{\rm ev}$ eigenvectors of $A(k)$ whose eigenvalues lie closest to zero, i.e., to the Fermi level, using sparse shift-invert diagonalization. When $\mu_N\neq\mu_S$, we add the corresponding eigenvectors of the S-side particle block, so that the basis contains states close to both Fermi levels. All vectors are orthonormalized by a singular-value decomposition, and singular values below $10^{-8}$ of the largest are discarded. This gives a $4N_\perp\times M$ matrix $U$ whose $M$ columns are the retained orthonormal transverse states. For $\mu_N\neq\mu_S$, about half of the $2N_kn_{\rm ev}$ candidate vectors are linearly dependent and are removed in this step. Because the hole block of $h$ and $T$ equals minus the particle block, the same basis is used for holes, $P=\mathrm{diag}(U,U)$. The projected matrices
\begin{equation}
\tilde h_{N,S}=P^\dagger h_{N,S}P,\qquad \tilde T=P^\dagger T P
\end{equation}
define a strictly one-dimensional tight-binding chain with $2M$ orbitals per site ($M$ particle and $M$ hole). This is a Galerkin projection of the full 3D model, built from the same discretized Hamiltonian with no additional approximation, and it becomes exact as $M\to 4N_\perp$. The chain consists of a semi-infinite N lead $(\tilde h_N,\tilde T)$, one N slice and one S slice at the interface, and a semi-infinite S lead $(\tilde h_S,\tilde T)$. We obtain the scattering matrix at energy $E$ with KWANT, and the conductance is
\begin{equation}
G(E)=\frac{e^2}{h}\left[N(E)-R_{ee}(E)+R_{he}(E)\right],
\end{equation}
where $N$ is the number of propagating electron modes in N, and $R_{ee}$ and $R_{he}$ are the total normal and Andreev reflection probabilities.

\section{Parameters for the strain calculations}
\label{app:strain}
The original Bir-Pikus Hamiltonian\cite{Willatzen2009,Abadillo-Uriel2023, Valvo2025} can be written as 
\begin{widetext}
\begin{equation}
    H_{BP} = \begin{pmatrix}
         -a_v\epsilon_A -\frac{1}{2}b_v\epsilon_D & 0  &d_v(\epsilon_{xz}-i\epsilon_{yz}) & \frac{\sqrt{3}}{2}b_v(\epsilon_{xx} - \epsilon_{yy})-id_v\epsilon_{xy} \\
         0 &  -a_v\epsilon_A -\frac{1}{2}b_v\epsilon_D & \frac{\sqrt{3}}{2}b_v(\epsilon_{xx} - \epsilon_{yy})+id_v\epsilon_{xy} & -d_v(\epsilon_{xz}+i\epsilon_{yz}) \\
         d_v(\epsilon_{xz}+i\epsilon_{yz}) & \frac{\sqrt{3}}{2}b_v(\epsilon_{xx} - \epsilon_{yy})-id_v\epsilon_{xy} & -a_v\epsilon_A +\frac{1}{2}b_v\epsilon_D & 0 \\
          \frac{\sqrt{3}}{2}b_v(\epsilon_{xx} - \epsilon_{yy})+id_v\epsilon_{xy}& -d_v(\epsilon_{xz}-i\epsilon_{yz}) & 0 & -a_v\epsilon_A +\frac{1}{2}b_v\epsilon_D 
     \end{pmatrix} 
\end{equation}
\end{widetext}
where $\epsilon_A = 2\epsilon_{xx}+\epsilon_{zz}$ and $\epsilon_D = 2\epsilon_{xx}-2\epsilon_{zz}$.
In the main text and for all results we consider  long range strain fluctuations (from substrate) and take  $\epsilon_{xx} = \epsilon_{yy}$ and $\epsilon_{xz} = \epsilon_{yz}$.\cite{Valvo2025}
We take strain parameters to model a typical stack with Ge grown on SiGe.  The Ge 2DHG in our model is then compressively strained in-plane, and tensile out of plane.  The values used for the deformation- and the strain  parameters are all taken to be constant in our thin sample, and are taken to be\cite{Abadillo-Uriel2023,Valvo2025} 
\begin{equation}
    \begin{split}
   % a_v & = 0 \\ %2.00 \mathrm{ eV} \\
    b_v & = 2.16 \mathrm{ eV} \\
    d_v & = 6.06 \mathrm{ eV} \\
    \epsilon_{xx}  & = \epsilon_{yy} = -0.0061 \\
    \epsilon_{zz}  & = 0.001 \\
    \epsilon_{xy}  & = 1\cdot 10^{-5} \\
    \epsilon_{xz}  & = \epsilon_{yz} = 1\cdot 10^{-4}.  \\
\end{split}
\end{equation}
The parameter $a_v$ is set to zero, since it gives a constant energy shift only.

\begin{figure*}[h]
    \centering
    \includegraphics[width=1\linewidth]{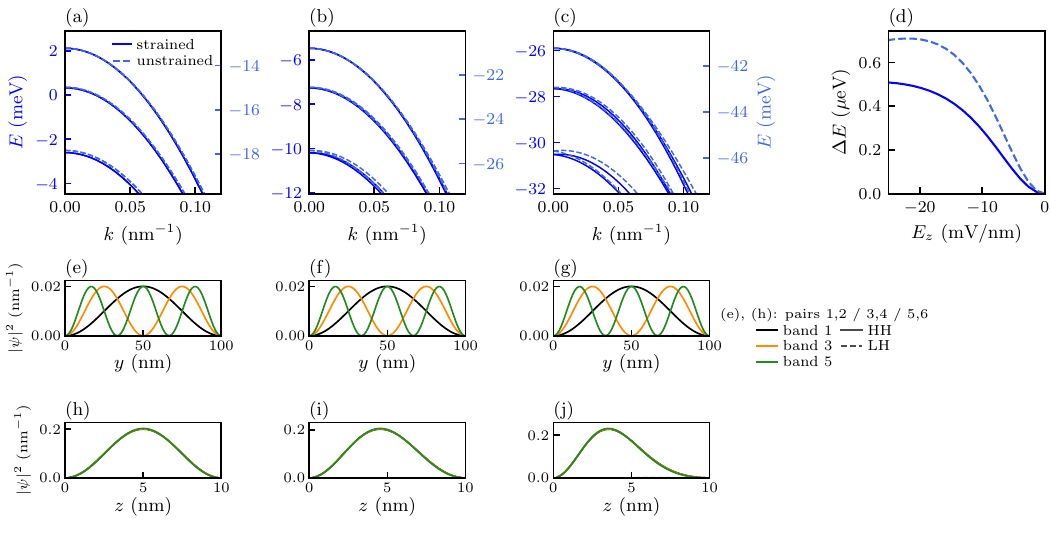} 
    \caption{(a) -- (c): Bulk bands for $L_y \times L_z = 100$~nm~$\times 10$~nm with (a) no electric field applied, (b) $E_z = -1.56$~mV/nm (c) $E_z = -6.25$~mV/nm, and $E_y = 0$.  The bands for the unstrained case have been adjusted with a constant energy shift so that the topmost band edge align with the strained case. Here the lattice constant $a= 1$~nm.  (d) Direct Rashba band splitting as a function of applied voltage as estimated effective parameter $\alpha$. (e) --  (g) Probability densities corresponding to the bands shown above. The bands are almost pure HH subbands with less than $0.5 \%$ weight in the LH basis, and lie on top of each other.}
    \label{fig:Ez}
\end{figure*}

\section{Out-of-plane electric field}
\label{app:Ez}
When applying an electric field out of plane, $E = E_z z$, the HH and LH basis bands are not mixed even for a large field, see Fig.~\ref{fig:Ez}. We see that in contrast to an in-plane field $E = E_y y$, the HH--LH mixing as well as the Rashba split is relatively small, comparable to the case without an applied field. This qualitative difference, which can be seen both for the strained and unstrained cases, is mainly due to that the extension  is larger in the $y$ direction, allowing for stronger displacement of the holes in this case. This displacement causes a situation similar to that of  the quasi-one dimensional wire, where strong confinement mixes HH and LH without an electric field (cf.~Fig.\ref{fig:bulkbands}(a)). 

When changing the direction in which the electric field is applied to the stack ($z$) direction, there is no visible band mixing, and the induced Rashba split is very small ($\sim 5000$ times smaller than for an in-plane field). When the electric field is along $z$, confinement in $y$ is small.  The compressive strain and the electric field in $z$ favors $z$ as the HH quantization axis. For high field 6.25 mV/nm, the HH–-LH splitting is even larger than confinement and strain give on their own and the topmost states are nearly pure HH.  This is radically different from the case of the in plane field case. The thin hole gas in the $z$ direction does not allow for the holes to be misplaced as much as in the long $y$ direction (at equal field strengths), so that the effect in the case of finite $E_z$ is similar to that of no field, even at large field strengths. One can also see it as the thin $z$ layer does not allow for as large voltages to be applied, so that the effect is smaller here.

\end{document}